\documentclass[11pt]{article}
\usepackage[margin=1in]{geometry}
\usepackage{amsmath,amssymb}
\usepackage{booktabs}
\usepackage{graphicx}
\usepackage{caption}
\usepackage[hidelinks]{hyperref}
\usepackage{setspace}
\newcommand{\qregark}{\texttt{qregark}}
\newcommand{\qreghac}{\texttt{qreg\_hac}}
\newcommand{\praisk}{\texttt{praisk}}

\title{Interrupted time series analysis with quantile regression: A practical guide to evaluating intervention effects across the outcome distribution}
\author{Ariel Linden, DrPH \\
University of California, San Francisco \\
Department\ of Medicine \\
Division of Clinical Informatics \& Digital Transformation (DoC-IT)\\
San Francisco, CA, USA}
\date{}

\begin{document}
\maketitle

\begin{abstract}
\setlength{\emergencystretch}{2em}\noindent Interrupted time series analysis commonly uses linear regression to evaluate
intervention-associated changes in the mean, but interventions may also affect
other regions of the outcome distribution. This tutorial introduces quantile
regression for evaluating changes in the median and other conditional quantiles
while accounting for serial dependence. Three approaches are considered:
heteroskedasticity- and autocorrelation-consistent (HAC) inference, conditional
Cochrane--Orcutt (CO)-type estimation, and Prais--Winsten (PW)-type estimation with autoregressive errors. Two examples using artificial data illustrate the evaluation of a prediabetes management intervention, including model specification, dependence assessment, estimation, graphical presentation, and interpretation. The first compares mean and median
estimates under heavy-tailed variation; the second illustrates how examining
several quantiles reveals declining variability that a central summary alone
would not describe. Supporting simulations compare the approaches across series
lengths, dependence structures, innovation distributions, and quantiles. PW- and CO-type estimation generally provided better confidence-interval coverage and fewer false-positive findings than HAC inference under positive autocorrelation, although none performed reliably across all strongly persistent conditions. HAC inference detected intervention effects more frequently, but much of this apparent advantage diminished after accounting for its higher false-positive rate. This tutorial provides practical guidance and illustrates the analyses using the community-contributed Stata programs \qreghac\ and \qregark.
\end{abstract}

%======================================================================
\section{Introduction}\label{sec:intro}
%======================================================================
Interrupted time series analysis (ITSA) is widely used in clinical, health
services, and public health research to evaluate interventions when
randomization is infeasible \cite{CampbellStanley1966,Shadish2002,Linden2015}.
Observations collected at regular intervals before and after an intervention are used to estimate the pre-intervention trend and changes in the level and trend of the outcome following the intervention. The availability of repeated
pre-intervention observations also helps distinguish intervention-related
changes from regression to the mean \cite{Linden2007rtm}. Valid inference
depends not only on specifying these intervention-associated changes but also on selecting a model that addresses the research question and accounts for the
temporal dependence among observations.

For continuous outcomes, ITSA commonly uses linear regression to evaluate
changes in the conditional mean \cite{Wagner2002,Linden2015,Bernal2017}. This
is appropriate when the research question concerns the average outcome, but an
intervention may affect other regions of the distribution. For example, a
diabetes management intervention might reduce high daily glucose values more
than typical values, or reduce day-to-day variability without substantially
changing the average. An analysis of the mean alone cannot establish whether
intervention-associated changes occur throughout the distribution or are
concentrated in its lower or upper regions. Moreover, occasional extreme
observations can strongly influence a least-squares fit, making it useful to
examine whether conclusions differ when other regions of the outcome
distribution are evaluated \cite{Koenker2005}.

Quantile regression extends regression analysis from the conditional mean to selected conditional quantiles, including the median and other percentiles \cite{KoenkerBassett1978,Koenker2005}. In ITSA, the segmented regression structure can therefore be used to estimate intervention-associated changes in level and trend at each quantile of interest \cite{Moineddin2021}. This provides a complementary approach to linear regression, with the choice guided by the research question.

Serial dependence---the tendency for observations close together in time to be
correlated---must be considered separately from the region of the outcome
distribution being evaluated. In linear regression, two strategies are common. The
first models autoregressive errors explicitly, using Prais--Winsten (PW) or
Cochrane--Orcutt (CO) regression; an autoregressive process of order $k$, denoted
AR($k$), allows the current error to depend on the errors from the preceding $k$
periods. The second retains the ordinary least-squares (OLS) coefficient estimates
and adjusts their standard errors using the Newey--West estimator
\cite{PraisWinsten1954,CochraneOrcutt1949,NeweyWest1987}. PW and
CO transform the outcome and regressors to account for the
specified autoregressive process, differing principally in their treatment of
the initial observations. Newey--West instead estimates a heteroskedasticity-
and autocorrelation-consistent (HAC) covariance matrix without changing the OLS
coefficients. Previous work has compared Newey--West and PW methods
in controlled ITSA with higher-order autoregressive errors
\cite{Linden2026jscs}, while related work on proportion outcomes has examined
the importance of addressing both boundedness and autocorrelation
\cite{Linden2026prop}.

This tutorial provides practical guidance for evaluating intervention effects across the outcome distribution while accounting for serial dependence. It examines quantile regression with HAC inference \cite{GalvaoYoon2024} and CO- and PW-type autoregressive estimation \cite{CourseyNyquist1986,DielmanRose1997,Dielman2011,Tian2018}, available through the community-contributed Stata programs \qreghac\ \cite{qreghac} and \qregark\ \cite{qregark}. Two examples using artificial data illustrate the evaluation of a prediabetes management intervention. The first compares mean and median estimates under heavy-tailed variation; the second examines changes at the 25th, 50th, and 75th percentiles when variability decreases after the intervention. The examples demonstrate model specification, assessment of autocorrelation, estimation, graphical presentation, and interpretation. Supporting simulations compare the approaches under a range of conditions, with technical details provided in the Supplementary Material.

%======================================================================
\section{Quantile regression for interrupted time series analysis}\label{sec:methods}
%======================================================================

This section introduces the quantile ITSA model and summarizes three approaches
to accounting for serial dependence. The statistical formulations, estimation
procedures, and covariance calculations are detailed in Supplementary Sections
S1.1--S1.5.

\subsection{Model specification and interpretation}\label{sec:model}

The segmented regression structure used in linear ITSA can also be used to
model selected conditional quantiles of a continuous outcome
\cite{KoenkerBassett1978,Koenker2005,Linden2015,Moineddin2021}. For a single
series, the quantile-regression model is
\begin{equation}
Q_{\tau}(Y_t\mid \mathbf{x}_t) = \beta_0(\tau) + \beta_1(\tau)T_t
+ \beta_2(\tau)X_t + \beta_3(\tau)(T_t-T_0)X_t,
\label{eq:model}
\end{equation}
where $Q_{\tau}(Y_t\mid \mathbf{x}_t)$ is the conditional $\tau$th quantile of
the outcome, $T_t$ indexes time, $T_0$ denotes the intervention time, and $X_t$
equals zero before the intervention and one from the intervention onward. Time
is coded zero at the beginning of the series. The term $(T_t-T_0)X_t$ equals
zero before and at the intervention and increases by one each subsequent
period.

The coefficients have interpretations analogous to those in linear ITSA, but
refer to the selected quantile rather than the conditional mean. Specifically,
$\beta_0(\tau)$ represents the baseline level, $\beta_1(\tau)$ the
pre-intervention trend, $\beta_2(\tau)$ the immediate level change, and
$\beta_3(\tau)$ the change in trend following the intervention. For example,
at $\tau=0.50$, $\beta_3(0.50)$ represents the difference between the
post-intervention and pre-intervention trends in the conditional median, rather
than the conditional mean. The
post-intervention trend is $\beta_1(\tau)+\beta_3(\tau)$. At $h$ periods after
the intervention, the difference from continuation of the pre-intervention
trajectory is $\beta_2(\tau)+h\beta_3(\tau)$ \cite{Linden2015,Linden2017}.

Setting $\tau=0.50$ models the median, whereas $\tau=0.25$ and $\tau=0.75$
model the 25th and 75th percentiles. At a given time and intervention status, the
fitted median represents the middle of the modeled outcome distribution; the fitted
75th percentile represents a value below which approximately three-quarters of that
distribution lies. Separate models therefore describe
intervention-associated changes in different regions of the conditional
outcome distribution. These are changes in quantiles, not effects among fixed
subgroups: observations need not remain in the same region of the distribution
over time.

\subsection{Accounting for serial dependence}\label{sec:estimators}

We focus on three approaches that parallel established strategies for
accounting for serial dependence in linear regression: quantile regression with
HAC inference, conditional CO-type estimation, and PW-type estimation. This
focus provides continuity with previous comparisons of Newey--West and PW
methods in ITSA and related extensions of autoregressive modeling to proportion
outcomes \cite{Linden2026jscs,Linden2026prop}. HAC inference adjusts the
covariance matrix without explicitly modeling the error process, whereas the
CO- and PW-type approaches estimate the regression coefficients jointly with an
AR($k$) error structure.

\paragraph{Quantile regression with HAC inference.} Quantile regression with HAC
inference retains the fitted coefficients and adjusts their standard errors for
heteroskedasticity and autocorrelation, providing a counterpart to linear
regression with Newey--West standard errors \cite{NeweyWest1987,GalvaoYoon2024}. It
does not require specification of an AR order. Instead, a kernel and bandwidth
determine how correlations across time contribute to the standard-error
calculation; these can be prespecified or selected automatically
\cite{Andrews1991,GalvaoYoon2024}. The adjustment does not remove autocorrelation
from the residuals. Technical details are provided in Supplementary Section S1.2.

\paragraph{Conditional CO-type estimation.} CO-type estimation explicitly models an
AR($k$) error process and estimates its coefficients together with the regression
coefficients \cite{Tian2018}. The first $k$ observations are used to initialize the
error process but do not contribute separate terms to the estimation criterion.
This treatment of the initial observations can affect estimation in short series
with persistent errors \cite{DielmanRose1997,Dielman2011}.

\paragraph{PW-type estimation.} PW-type estimation also models AR($k$) errors but
retains contributions from the initial observations through a transformation
\cite{PraisWinsten1954,DielmanRose1997,Dielman2011}. It requires a stationary error
process, meaning that the error distribution remains stable over time and the
influence of earlier errors diminishes. The quantile adaptation requires additional
adjustments and uses an approximate covariance calculation. These procedures and
their qualifications are detailed in Supplementary Section S1.3.

Quantile regression with HAC inference and the two AR-error approaches (CO and PW)
do not always describe exactly the same quantiles, because CO and PW also account
for preceding errors when modeling the outcome. Their interpretation is most
directly comparable when the error distribution remains stable over time. Changes
in variability, as in Example 2, therefore require additional caution. These
distinctions and the interpretation of baseline levels and intervention contrasts
are explained in Supplementary Section S1.4.

AR-order selection and HAC bandwidth selection are separate decisions. For the
AR-error approaches, the selected order should adequately account for temporal
dependence, assessed by examining the errors that remain after the AR process is
accounted for. For HAC inference, the bandwidth governs how correlations across
time are weighted in the standard-error calculation rather than the order of a
fitted error process. The examples demonstrate these decisions and
their implications for interpretation. The quantile analyses can be performed using
the Stata commands \qreghac\ and \qregark; \praisk\ is used for the mean-regression
comparison in Example 1.

%======================================================================
\section{Illustrative examples}\label{sec:examples}
%======================================================================

\subsection{Example 1: Median versus mean effects}\label{sec:ex1}

The first example examines whether occasional large deviations lead mean and
median regression to describe an intervention differently. We constructed an
artificial dataset representing a prediabetes management intervention. Such
programs use clinical and behavioral strategies to improve outcomes among
individuals at elevated risk of disease
\cite{LindenAdlerMilstein2008,LindenKarlson2013}, with lifestyle interventions
commonly used to prevent progression from prediabetes to type 2 diabetes
\cite{Biuso2007}.

The dataset represents daily average blood glucose measured using a continuous
glucose monitor for 180 days before and 180 days after a lifestyle intervention.
The underlying trajectory began at 108 mg/dL and increased by 0.05 mg/dL per day
before the intervention. Afterward, it declined by 0.03 mg/dL per day, giving a
true change in trend of $-0.08$ mg/dL per day. No immediate level change was
specified. Heavy-tailed variation produced occasional large deviations from this
trajectory, and AR(2) errors, with coefficients of 0.5 and $-0.4$, introduced
serial dependence. The intervention changed the trend equally for the mean and all
quantiles, allowing us to examine how closely the analyses recovered a common
underlying change. The generating equations, innovation distribution, and
initialization procedure are provided in Supplementary Section S2.1.

\begin{figure}[p]
\centering
\includegraphics[width=\textwidth]{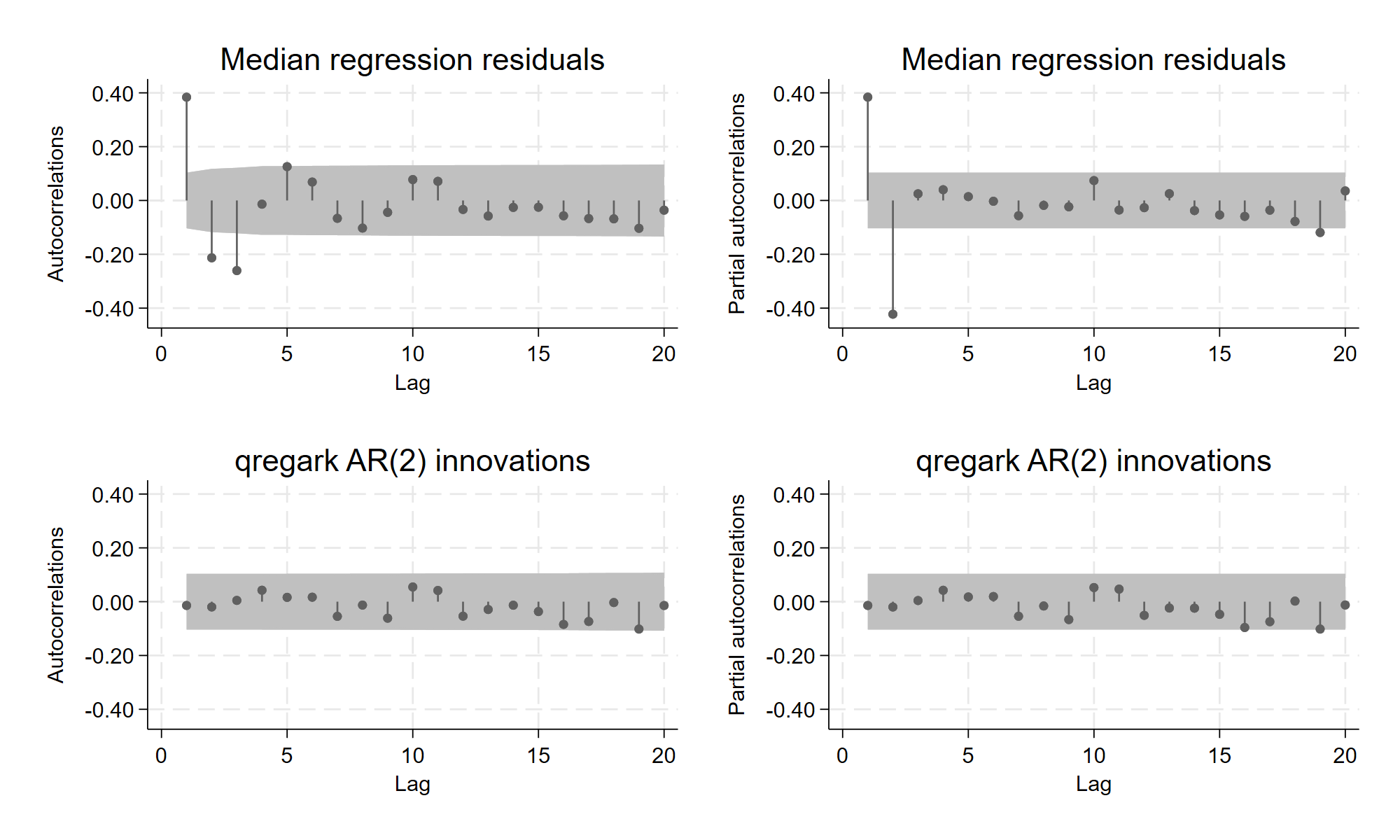}
\caption{Example 1: autocorrelations (left) and partial autocorrelations
(right) of the median regression residuals, which are also the residuals of
\qreghac\ (top), and of the AR(2) innovations from \qregark\ (bottom). Shaded
areas are 95\% confidence bands.}
\label{fig:ex1-acf}
\end{figure}

We first fitted linear and median regression models without an autocorrelation
adjustment and examined their residuals. Both showed substantial partial
autocorrelations at the first two lags, suggesting that errors from the preceding
two days were important (Figure~\ref{fig:ex1-acf}). The Cumby--Huizinga test also
rejected the null of no autocorrelation \cite{CH1992,actest}. We therefore
compared AR(1) and AR(2) specifications and checked whether dependence remained
after fitting each model. An AR(1) median model left appreciable dependence,
whereas an AR(2) model largely removed it. After AR(2) adjustment, portmanteau
tests did not reject the null of no autocorrelation through lag 20 in the errors
remaining after accounting for the AR process, for either the mean or median
model. Detailed diagnostic results are provided in Supplementary Section S2.3 and
Table S1.

To compare the mean and median while keeping the treatment of autocorrelation
comparable, we used PW regression for the mean (\praisk\ \cite{praisk}) and
PW-type regression for the median (\qregark\ \cite{qregark}), both with AR(2)
errors. This avoids changing both the outcome summary and the autocorrelation
strategy, as would occur when comparing PW-type median regression with linear
regression using Newey--West standard errors. CO-type median regression and
quantile HAC inference were included as additional comparisons, with automatic
bandwidth selection used for HAC. The main quantity of interest was the change in
trend; the post-intervention trend was also reported to distinguish a slowing
increase from an actual decline.

\begin{figure}[p]
\centering
\includegraphics[width=\textwidth]{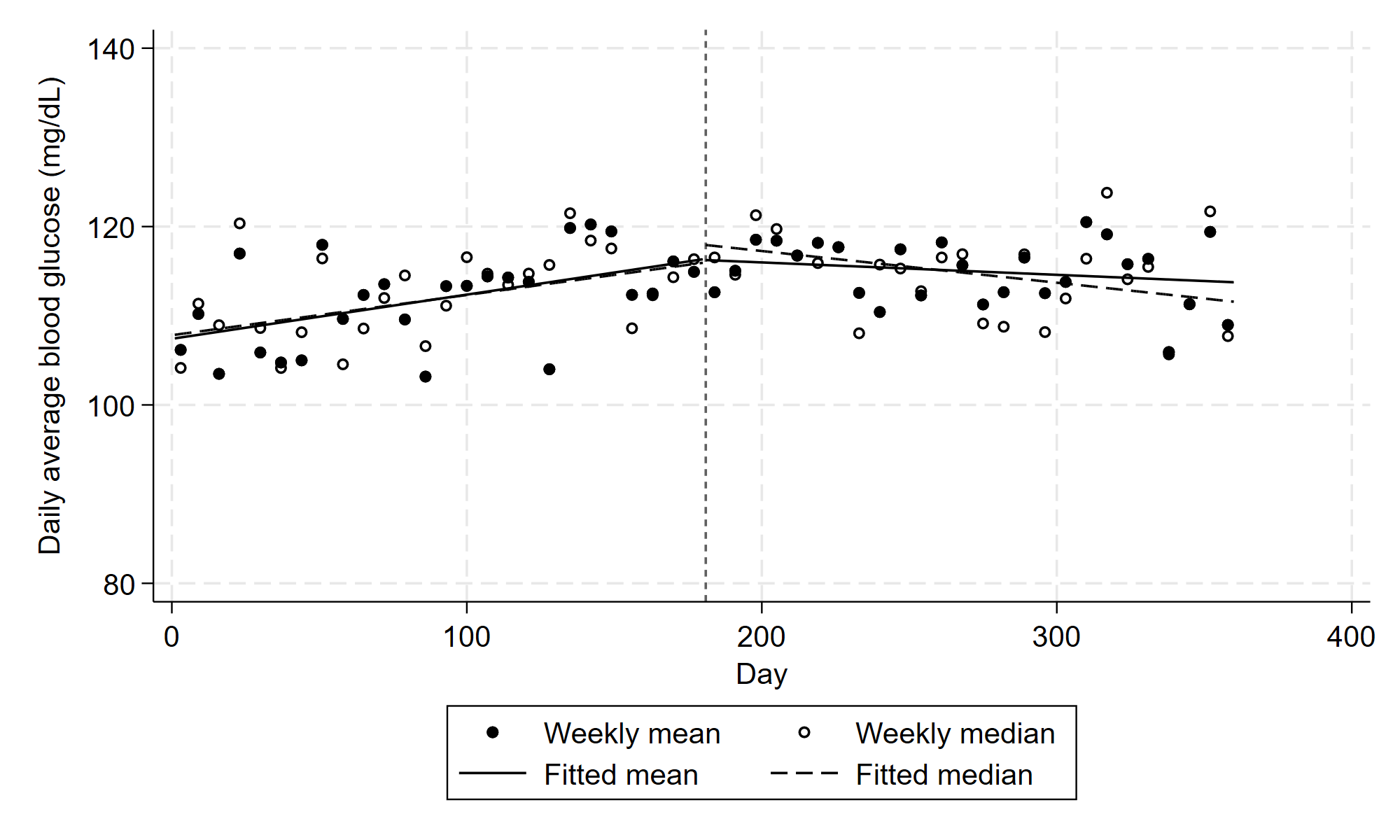}
\caption{Example 1: weekly means and medians of daily average blood glucose,
with the fitted trends from Prais--Winsten AR(2) regression (mean; \praisk) and
quantile AR(2) regression (median; \qregark). The vertical line marks the start
of the intervention (day 181). Models were fitted to the daily data; weekly
summaries are shown for display and are described in Supplementary Section
S2.2.}
\label{fig:ex1-itsa}
\end{figure}

Table~\ref{tab:ex1} presents the results. All four methods identified a negative
change in trend, and the median estimates were close to the true value of $-0.08$
mg/dL per day. However, their descriptions of the post-intervention trajectory
differed. PW mean regression estimated a decline of 0.014 mg/dL per day that was
not statistically significant ($p=0.35$), compared with the specified decline of
0.03 mg/dL per day. PW-type median regression estimated a decline of 0.036 mg/dL
per day ($p=0.004$). The other median approaches gave similar estimates.
Figure~\ref{fig:ex1-itsa} displays the fitted mean and median trajectories; weekly
summaries are shown for readability, although all models were fitted to daily
observations. The display summaries are described in Supplementary Section S2.2.

Least-squares estimation gives greater weight to large deviations than median
regression \cite{Koenker2005}. In this dataset, the median analyses more closely
recovered the specified post-intervention trend, and the AR-error median analyses
had smaller estimated standard errors than the mean analysis. These findings
concern one artificial realization, not a general ranking of the methods. Because
the true mean and median trend changes are equal by construction, the differences
between their estimates illustrate how the estimators respond to the heavy-tailed
observations, rather than different underlying intervention effects.

\subsection{Example 2: Effects at different quantiles}\label{sec:ex2}

The second example examines what an intervention changes when it reduces
variability as well as altering the central trajectory. We constructed another
artificial dataset using the same prediabetes setting and observation schedule:
180 daily observations before and 180 after the intervention. The underlying
central trajectory again increased by 0.05 mg/dL per day before the intervention
and declined by 0.03 mg/dL per day afterward, with no immediate level change. The
errors followed the same AR(2) structure, but their variability decreased after
the intervention. Consequently, changes in the lower and upper regions of the
distribution need not follow the median. Full data-generation details are
provided in Supplementary Section S2.1.

\begin{figure}[p]
\centering
\includegraphics[width=\textwidth]{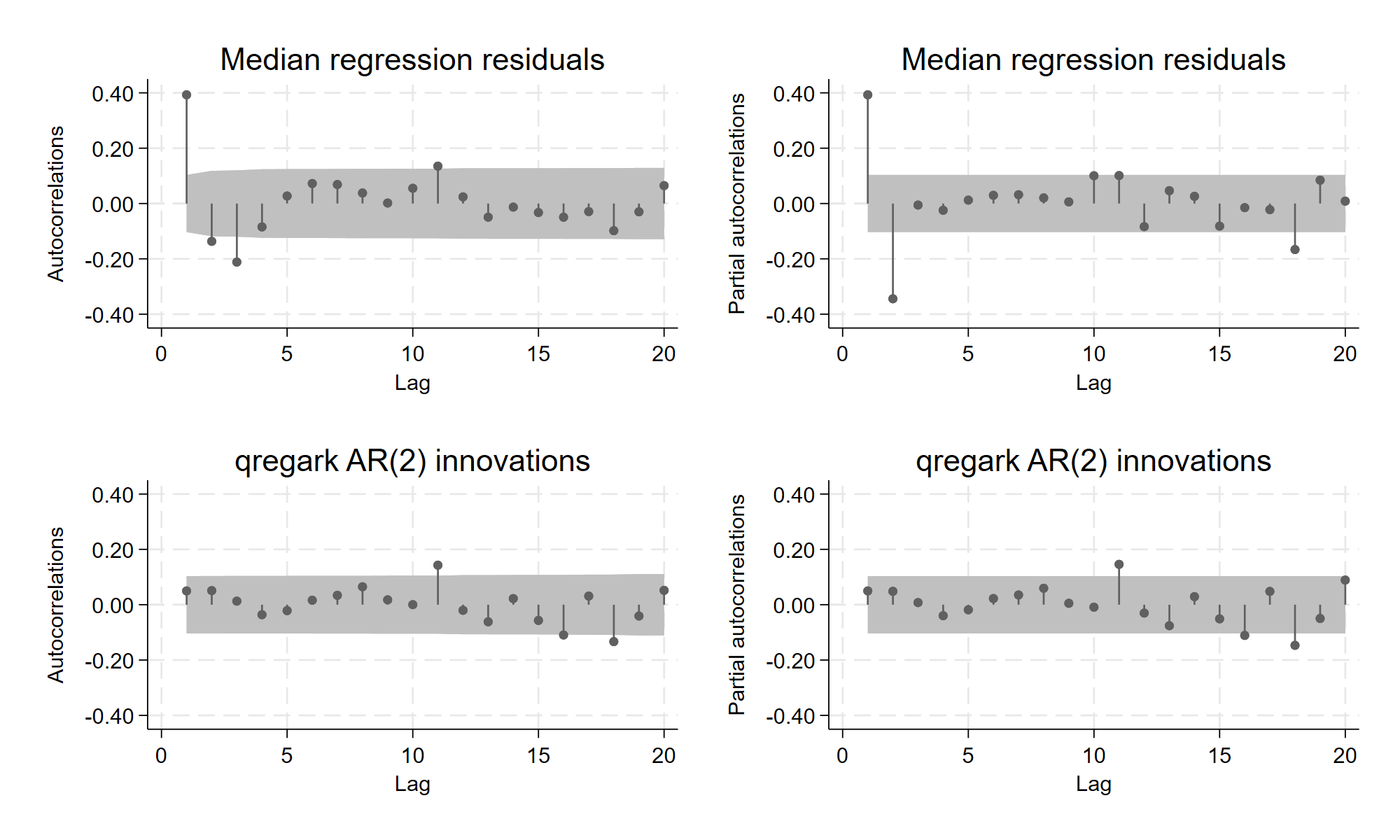}
\caption{Example 2: autocorrelations (left) and partial autocorrelations
(right) of the median regression residuals, which are also the residuals of
\qreghac\ (top), and of the AR(2) innovations from \qregark\ at the median
(bottom). Shaded areas are 95\% confidence bands.}
\label{fig:ex2-acf}
\end{figure}

We fitted models at the 25th, 50th, and 75th percentiles using PW-type
estimation, CO-type estimation, and quantile HAC inference. The explicit
autoregressive models used AR(2) errors, while HAC inference used automatic
bandwidth selection. As in Example 1, for the PW-type fits, we examined the errors
remaining after AR adjustment to assess whether temporal dependence remained. Figure~\ref{fig:ex2-acf} shows that the AR(2) adjustment removed the
prominent short-lag dependence. Heteroskedasticity-robust Cumby--Huizinga tests
did not reject the null of no remaining autocorrelation through lag 20 at the 25th
percentile or median, but did reject at the 75th percentile ($p=0.044$). This
diagnostic finding suggests possible remaining dependence at the upper quantile,
although the test $p$-values are approximate after quantile AR estimation
(Supplementary Section S2.3).
Detailed diagnostic results are provided in Supplementary Section S2.3 and
Table S2.

\begin{figure}[p]
\centering
\includegraphics[width=\textwidth]{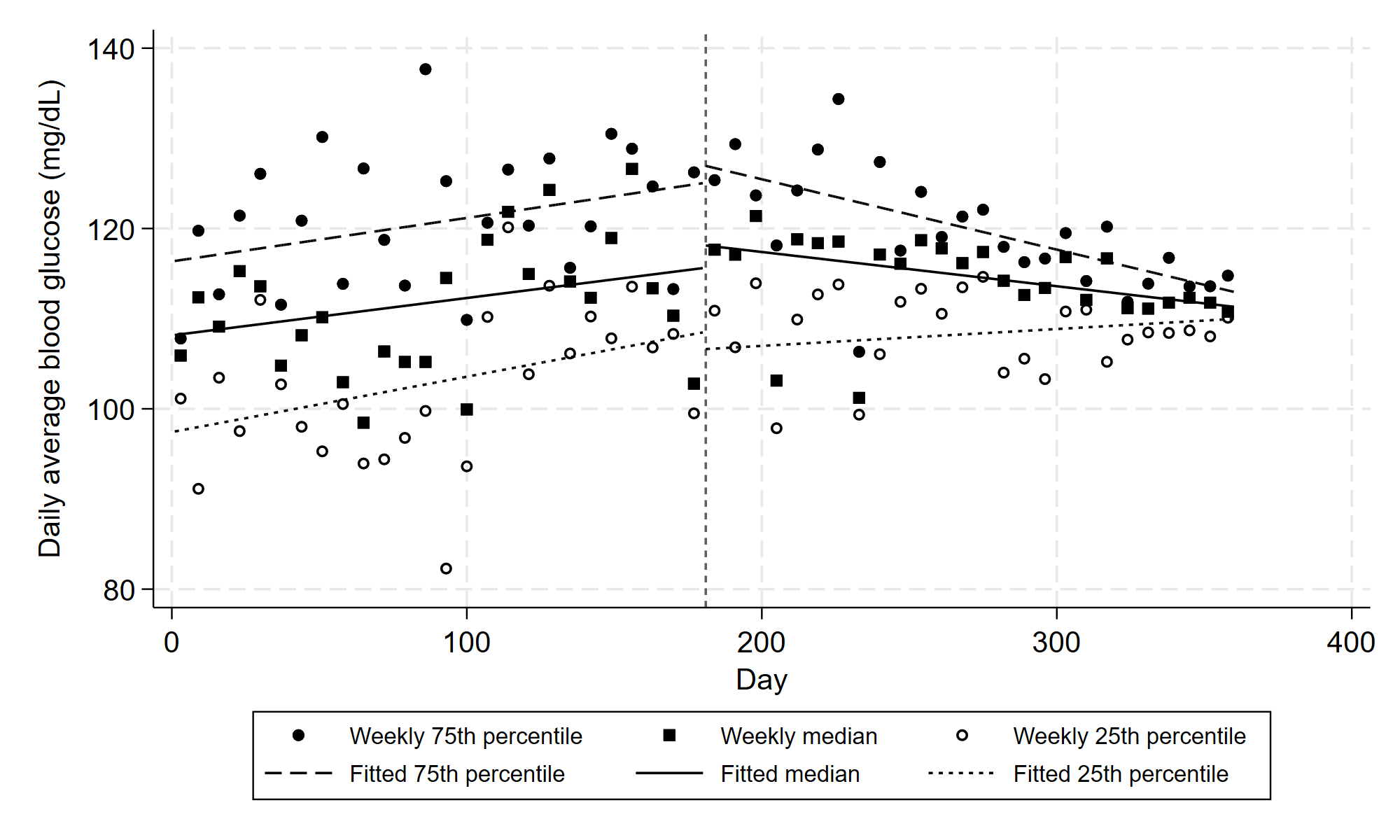}
\caption{Example 2: weekly 25th, 50th, and 75th percentiles of daily average
blood glucose, with the fitted trends from quantile AR(2) regression
(\qregark) at $\tau=0.25$, $0.50$, and $0.75$. The vertical line marks the start
of the intervention (day 181). Models were fitted to the daily data; weekly
summaries are shown for display and are described in Supplementary Section
S2.2.}
\label{fig:ex2-itsa}
\end{figure}

The PW-type estimates illustrate the distributional pattern (Table~\ref{tab:ex2}).
After the intervention, the 75th percentile declined by 0.078 mg/dL per day,
compared with 0.038 mg/dL per day at the median. The estimated post-intervention
trend at the 25th percentile was slightly positive and not statistically
significant (0.019 mg/dL per day; $p=0.25$). The fitted trajectories converge over
the post-intervention period, reflecting the narrowing distribution
(Figure~\ref{fig:ex2-itsa}). A mean or median analysis alone would not describe
this contrast between the lower and upper regions. Weekly summaries are used for
display, with all models fitted to daily observations; their construction is
described in Supplementary Section S2.2.

These estimates describe quantile trajectories, not fixed groups of
``high-glucose'' and ``low-glucose'' days. A formal comparison between
quantile-specific effects would require a direct statistical contrast. CO-type
estimation and quantile HAC inference produced broadly similar patterns, but the
changing variability challenges the stable-error assumptions of the AR-error
models. Agreement between the fitted trajectories should therefore not be
interpreted as confirmation that every model is appropriate.

%======================================================================
\section{Supporting simulation evidence}\label{sec:sims}
%======================================================================
A simulation study evaluated estimation and inference for the change in trend. The
study followed the ADEMP framework, which organizes simulation studies around their
aims, data-generating mechanisms, estimands, methods, and performance measures
\cite{Morris2019}. The primary design varied series length (20--100 observations),
nine AR(1)--AR(3) specifications, normal and heavy-tailed innovations, the 25th,
50th, and 75th percentiles, and null and nonzero intervention effects. Secondary
designs examined extreme quantiles, skewed innovations, and misspecified
dependence. Each condition was replicated 1,000 times. The intervention shifted the
entire distribution, so all methods targeted the same change in trend. Analyses
compared CO- and PW-type estimation with HAC inference using either automatic
bandwidth selection (quadratic-spectral kernel) or a prespecified short bandwidth
(Bartlett kernel).
The complete design, performance measures, and results are provided in
Supplementary Sections S3--S4 and Tables S3--S10.

Type I error describes how often a method reports an intervention effect when
none exists; confidence-interval coverage describes how often the interval contains
the true effect. The principal differences concerned the reliability of inference
rather than bias. CO- and PW-type estimation generally provided better Type I error
control and confidence-interval coverage than the HAC procedures under positive
dependence, but none consistently maintained the intended false-positive rate and
confidence-interval coverage under strong persistence. All four approaches
performed more satisfactorily under oscillating AR(1) and AR(2) dependence. Much of
the higher power of HAC inference was associated with inflated Type I error. After
comparing power using thresholds that gave each method the same false-positive
rate, the differences became substantially smaller, although HAC retained an
advantage in several settings.

CO- and PW-type estimation had similar Type I error, but PW-type estimates were
generally less variable. The secondary designs broadly reinforced these findings.
Overall, the simulations support explicit AR modeling when its assumptions are
appropriate, while showing that neither an AR adjustment nor HAC standard errors
guarantee reliable inference in short, persistently correlated series.

%======================================================================
\section{Discussion}\label{sec:discussion}
%======================================================================

Quantile regression broadens the questions that can be addressed using interrupted
time series analysis. Linear regression remains appropriate when the research
question concerns changes in the conditional mean, but the mean alone does not
describe how an intervention affects other regions of the outcome distribution.
Examining the median and other quantiles can distinguish changes in the central
trajectory from changes concentrated in the lower or upper regions. The choice
should therefore follow the substantive question rather than an assumption that
either linear or quantile regression is universally preferable
\cite{KoenkerBassett1978,Koenker2005}.

The two examples illustrate different reasons for considering quantile
regression. In Example 1, the intervention produced the same underlying change in
trend for the mean and all quantiles, but occasional large deviations influenced
their estimates differently. This does not establish a general advantage of
median regression. Rather, it demonstrates why researchers analyzing heavy-tailed
outcomes may find it useful to examine whether their interpretation depends on a
least-squares fit.

Example 2 illustrates how an intervention can change variability as well as the
central trajectory. The fitted upper quantile declined more rapidly than the
median, whereas the lower quantile showed little evidence of a post-intervention
decline. Together, these trajectories described a narrowing distribution that a
mean or median analysis alone would not reveal. In an applied evaluation, such a
pattern could be relevant when unusually high outcomes are of particular concern.

Selecting the quantiles of interest and accounting for serial dependence are
separate decisions. Quantile HAC inference retains the ordinary quantile-regression
coefficients and adjusts their covariance matrix, whereas the CO- and PW-type
approaches explicitly model autoregressive errors
\cite{DielmanRose1997,Dielman2011,Tian2018,GalvaoYoon2024}. The simulations were
broadly consistent with previous comparisons in linear-regression ITSA
\cite{Linden2026jscs} and with simulation evidence for beta-regression ITSA
\cite{Linden2026betark,Linden2026prop}. Across these settings, HAC-based inference
generally produced higher rejection rates but poorer confidence-interval coverage
and Type I error control than explicit autoregressive modeling. The present study
extends this pattern to quantile regression, although false-positive findings
remained common under strong persistence. The apparent power advantage of HAC
inference became smaller after accounting for false-positive rates, reinforcing the
importance of considering whether greater detection comes at the expense of
reliable inference.

The methods also differ in their assumptions, which matters when outcome
variability changes over time. In Example 2, all three approaches described a
narrowing distribution, but the changing variability departs from the stable error
distribution assumed by the AR-error models. Similar fitted trajectories should
therefore not be taken as confirmation that every model is appropriate. The
relevant assumptions and interpretive distinctions are detailed in Supplementary
Sections S1.2--S1.4.

\subsection{Practical guidance}\label{sec:guidance}

The following steps provide a practical sequence for applying quantile ITSA.

\begin{enumerate}
\item \textbf{Specify the question and intervention model.} Select the quantiles
and intervention contrasts before examining the results. Decide whether the
intervention is expected to produce an immediate level change, a gradual change in
trend, or both. If the question is whether the outcome declined after the
intervention, estimate the post-intervention trend---not just the change from the
preceding trend \cite{Linden2015,Linden2017}.

\item \textbf{Plot the series and assess its temporal structure.} Mark the
intervention time and look for unusual observations, changing variability,
seasonality, or departures from the proposed trajectory. Fit an initial segmented
regression at the quantile of interest and examine the residual autocorrelation
and partial autocorrelation plots. These plots, together with appropriate tests,
can suggest a starting AR order, as demonstrated in Example 1
\cite{Bernal2017,CH1992,actest}.

\item \textbf{Fit the dependence-adjusted model and check what remains.} When an
AR-error specification is appropriate, PW-type estimation is a reasonable starting
point based on the simulations. After fitting the model, inspect the
autocorrelation and partial autocorrelation plots of the errors remaining after AR
adjustment, as illustrated in Figures~\ref{fig:ex1-acf} and~\ref{fig:ex2-acf}. Use
these plots alongside formal autocorrelation tests, such as the portmanteau and
Cumby--Huizinga tests used in the examples, to assess whether temporal dependence
remains \cite{CH1992,actest}. Substantial remaining dependence warrants
reconsideration of the AR order or regression specification; a nonsignificant test
alone does not establish that the adjustment is adequate. HAC inference is an
alternative that does not require an AR order, but it adjusts standard errors
rather than removing residual autocorrelation. Report its kernel and bandwidth
procedure \cite{GalvaoYoon2024,Andrews1991}. Neither approach guarantees reliable
inference in short series with strong persistence.

\item \textbf{Interpret the estimates alongside the fitted trajectories.} Report
intervention contrasts and confidence intervals in the outcome's original units.
Plot the fitted trajectories to help explain the findings:
Figure~\ref{fig:ex1-itsa} illustrates how mean and median estimates can differ,
while Figure~\ref{fig:ex2-itsa} shows how several quantiles can reveal a narrowing
distribution. Use these displays alongside the estimates and confidence intervals,
rather than as substitutes for them. Differences in statistical significance across
quantiles do not establish differences in effects; that requires a direct contrast
accounting for their covariance \cite{Koenker2005}.

\item \textbf{Assess sensitivity and report consequential differences.} Compare the
primary analysis with reasonable alternatives, such as CO-type estimation or HAC
inference. When comparing mean and median estimates, keep the treatment of serial
dependence comparable, as in Example 1. If the substantive conclusion changes
across specifications, report that uncertainty rather than selecting the smallest
$p$-value. Describe the model, dependence assessment, estimation settings, and
diagnostic findings sufficiently for readers to understand how the conclusion was
reached \cite{Linden2015,Bernal2017}.
\end{enumerate}

\subsection{Limitations}\label{sec:limitations}

Several limitations should be considered. The artificial examples illustrate
selected distributional patterns, and the simulation findings apply to the
conditions examined. Except in the misspecified-dependence design, the AR-error
analyses used the true AR order and therefore do not capture the additional
uncertainty of selecting an order in practice. The single-group design also cannot
exclude concurrent events or other changes coinciding with the intervention;
examining additional quantiles and accounting for autocorrelation do not resolve
these threats to causal interpretation
\cite{CampbellStanley1966,Shadish2002,Linden2015,Bernal2017,Linden2017challenges,Linden2017crossover}.
Finally, the analyses do not formally test differences between quantile-specific
effects. The contrasting trajectories in Example 2 should therefore be interpreted
descriptively; establishing differences requires joint inference accounting for the
covariance between estimates \cite{Koenker2005}.

%======================================================================
\section{Conclusions}\label{sec:conclusions}
%======================================================================
Quantile regression extends interrupted time series analysis beyond changes in the
mean, allowing researchers to evaluate intervention-associated changes in different
regions of the outcome distribution. The examples illustrate its usefulness when
extreme observations influence a least-squares fit and when an intervention changes
variability. Selecting the quantiles of interest and accounting for serial
dependence are separate decisions. PW- and CO-type estimation generally provided
better confidence-interval coverage and Type I error control than HAC inference in
the simulations, but all approaches could produce misleading confidence
intervals and tests under strong, persistent dependence. Researchers should therefore select quantiles on substantive grounds,
assess temporal dependence, and report effect estimates, uncertainty, and
sensitivity to reasonable modeling choices.

% Software and data availability: un-comment for journal submission
% \section*{Software and data availability}
% The analyses were performed in Stata 19.0/MP. The community-contributed commands
% \qreghac\ \cite{qreghac}, \qregark\ \cite{qregark}, \praisk\ \cite{praisk}, and
% \texttt{actest} \cite{actest} can be installed from the Statistical Software
% Components (SSC) archive. The Stata do-files and datasets needed to reproduce the
% examples, the simulation study, and all reported tables and figures are available
% at \url{https://github.com/ariellinden/qregark}.

\bibliographystyle{unsrt}
\bibliography{qreg_tutorial}

\clearpage
\begin{table}[p]
\centering
\caption{Example 1: estimated level change, change in trend, and
post-intervention trend (mg/dL; trends per day). True values: level change 0;
change in trend $-0.08$; post-intervention trend $-0.03$.}
\label{tab:ex1}
\small\setlength{\tabcolsep}{4pt}
\begin{tabular}{p{4.2cm}rrrrrr}
\toprule
 & \multicolumn{2}{c}{Level change} & \multicolumn{2}{c}{Change in trend}
 & \multicolumn{2}{c}{Post-intervention trend} \\
\cmidrule(lr){2-3}\cmidrule(lr){4-5}\cmidrule(lr){6-7}
Method & Estimate (SE) & $p$ & Estimate (SE) & $p$ & Estimate (SE) & $p$ \\
\midrule
PW mean regression & $-0.141$ (2.163) & 0.948 & $-0.063$ (0.021) & 0.002 & $-0.014$ (0.015) & 0.346 \\
PW-type median regression & 1.953 (1.819) & 0.283 & $-0.081$ (0.018) & $<0.001$ & $-0.036$ (0.012) & 0.004 \\
CO-type median regression & 1.759 (1.800) & 0.329 & $-0.076$ (0.017) & $<0.001$ & $-0.033$ (0.012) & 0.007 \\
Median regression with HAC inference & 1.171 (2.217) & 0.598 & $-0.079$ (0.025) & 0.001 & $-0.033$ (0.016) & 0.034 \\
\bottomrule
\end{tabular}
\par\smallskip
{\footnotesize PW, Prais--Winsten; CO, Cochrane--Orcutt; HAC, heteroskedasticity-
and autocorrelation-consistent; SE, standard error. All AR-error models include
AR(2) errors. Analyses were performed with \praisk\ (PW mean regression),
\qregark\ (PW- and CO-type median regression), and \qreghac\ (median regression
with HAC inference, automatic bandwidth). Post-intervention trends were estimated
with \texttt{lincom}. \praisk\ and \qreghac\ report $t$ statistics; \qregark\
reports $z$ statistics.}
\end{table}

\clearpage
\begin{table}[p]
\centering
\caption{Example 2: estimated change in trend and post-intervention trend (mg/dL
per day) at the 25th, 50th, and 75th percentiles.}
\label{tab:ex2}
\begin{tabular}{llrrrr}
\toprule
 & & \multicolumn{2}{c}{Change in trend} & \multicolumn{2}{c}{Post-intervention trend} \\
\cmidrule(lr){3-4}\cmidrule(lr){5-6}
Quantile & Method & Estimate (SE) & $p$ & Estimate (SE) & $p$ \\
\midrule
$\tau=0.25$ & PW-type & $-0.043$ (0.023) & 0.061 & 0.019 (0.016) & 0.251 \\
            & CO-type & $-0.046$ (0.024) & 0.052 & 0.023 (0.017) & 0.178 \\
            & HAC inference & $-0.061$ (0.027) & 0.023 & 0.009 (0.019) & 0.617 \\
\addlinespace
$\tau=0.50$ & PW-type & $-0.079$ (0.024) & 0.001 & $-0.038$ (0.017) & 0.025 \\
            & CO-type & $-0.079$ (0.025) & 0.001 & $-0.038$ (0.017) & 0.028 \\
            & HAC inference & $-0.074$ (0.033) & 0.026 & $-0.046$ (0.010) & $<0.001$ \\
\addlinespace
$\tau=0.75$ & PW-type & $-0.126$ (0.025) & $<0.001$ & $-0.078$ (0.018) & $<0.001$ \\
            & CO-type & $-0.121$ (0.026) & $<0.001$ & $-0.078$ (0.018) & $<0.001$ \\
            & HAC inference & $-0.120$ (0.028) & $<0.001$ & $-0.069$ (0.016) & $<0.001$ \\
\bottomrule
\end{tabular}
\par\smallskip
{\footnotesize PW-type and CO-type, Prais--Winsten-type and Cochrane--Orcutt-type
quantile regression with AR(2) errors (\qregark); HAC inference, quantile
regression with heteroskedasticity- and autocorrelation-consistent standard errors
and automatic bandwidth (\qreghac); SE, standard error.}
\end{table}

\clearpage

\clearpage

\clearpage

\clearpage

\end{document}